\documentclass[10pt,conference]{IEEEtran}
\IEEEoverridecommandlockouts

\usepackage[normalem]{ulem}
\useunder{\uline}{\ul}{}
\usepackage{amsmath}
\usepackage{amsfonts}
\usepackage{enumitem}
\usepackage[table,xcdraw]{xcolor}
\usepackage{multirow}
\usepackage{makecell}
\usepackage[most]{tcolorbox}
\usepackage{float}
\usepackage{stfloats}
\usepackage{placeins}
\usepackage[table]{xcolor}
\definecolor{rowgrey}{HTML}{EFEFEF}

\def\BibTeX{{\rm B\kern-.05em{\sc i\kern-.025em b}\kern-.08em
    T\kern-.1667em\lower.7ex\hbox{E}\kern-.125emX}}
    
\begin{document}

\title{Ask Me Anything: Towards Designing an Effective Code Chat Agent with Heterogeneous Information Sources}

\author{
\IEEEauthorblockN{
Hong Yi Lin\IEEEauthorrefmark{1}, 
Wachiraphan Charoenwet\IEEEauthorrefmark{1}, 
Patanamon Thongtanunam\IEEEauthorrefmark{1}, \\
Kla Tantithamthavorn\IEEEauthorrefmark{2},
Yong Sing You\IEEEauthorrefmark{3}, 
Zhiguo Yu\IEEEauthorrefmark{3}, 
Minwoo Jeong\IEEEauthorrefmark{3}, and 
Ming Wu\IEEEauthorrefmark{3}
}
\IEEEauthorblockA{\IEEEauthorrefmark{1}\textit{The University of Melbourne}, Australia}
\IEEEauthorblockA{\IEEEauthorrefmark{2}\textit{Monash University}, Australia}
\IEEEauthorblockA{\IEEEauthorrefmark{3}\textit{Atlassian}, USA}
}

\newcommand{\rqone}{What types of questions do software developers ask AI agents in enterprise environments?}
\newcommand{\rqtwo}{To what extent can explicit source-inference routing improve the performance of our Q\&A AI agent?}
\newcommand{\rqtwoOne}{To what extent can AI agents infer the information sources required to answer developers' questions?}
\newcommand{\rqtwoTwo}{How does an explicit routing layer impact overall agent performance in developer Q\&A?}

\newcounter{findingcounter}

\newtcolorbox{summarybox}{
    colback=gray!10,
    colframe=gray!30,
    sharp corners,
    boxrule=0.5pt,
    left=5pt, right=5pt,
    top=5pt, bottom=5pt,
    before skip=10pt,
    after skip=10pt
}

\newcommand{\summary}[1]{
    \stepcounter{findingcounter}
    \begin{summarybox}
        \textbf{Key Finding \thefindingcounter:} #1
    \end{summarybox}
}

\maketitle

\begin{abstract}
Modern enterprise-scale software development involves rapidly expanding codebases and increasingly heterogeneous ecosystems of artefacts, which makes it progressively harder for developers to understand, maintain, and support ongoing system development.
To support this need,  we develop Code Chat, an in-house question answering (Q\&A) agent that searches, retrieves, and synthesises domain-specific knowledge from diverse information sources across large scale enterprise ecosystems.
Although the agent can answer queries by drawing on information across all available sources, efficiency remains a key challenge given the sheer size of the search space.
Hence, to better inform the agent design, we conducted an empirical study of 300 developer queries to characterise common types and identify their required information sources.
Through thematic analysis, we find that 82–89\% of queries fall into three dominant categories: \textit{code search}, \textit{code understanding}, and \textit{tooling and service knowledge}. 
To effectively interact with diverse information sources, we develop a dedicated routing layer that explicitly infers relevant information sources that are likely required to answer developer queries.
Our routing layer significantly improves source-inference accuracy over the agent's implicit tool selection process by up to 49\%.
Finally, we demonstrate that integrating this routing layer improves overall agent performance, reducing latency by up to 55\% and cost by up to 70\%, while producing higher quality answers.
Our findings offer empirical insights into the questions developers ask in practice and the design of efficient AI agents for developer Q\&A in enterprise environments.
\end{abstract}

\begin{IEEEkeywords}
Software Engineering, Question Answering, Information Retrieval, AI Agents, Large Language Models
\end{IEEEkeywords}

\section{Introduction}
Software engineering is a knowledge intensive activity~\cite{DBLP:journals/infsof/DingLTV14} characterised by fragmented, heterogeneous, and often tacit knowledge distributed across multiple information sources~\cite{vasanthapriyan2015survey,DBLP:journals/iee/BorregoMCRG17,DBLP:journals/ijinfoman/ZahediSB16}.
As software systems scale, both the codebase and its surrounding ecosystem expand in parallel~\cite{1456074}, encompassing extensive peripheral artefacts, sprawling engineering workforces, and increasingly specialised responsibilities.
This growth introduces significant challenges for individual developers attempting to understand and maintain the system, as well as support its ongoing development~\cite{vasanthapriyan2015survey,DBLP:journals/infsof/AnquetilOSD07}.
At the organisational level, multi-project portfolios, monolithic repositories, and distributed teams further amplify this issue~\cite{vasanthapriyan2015survey,DBLP:journals/ijinfoman/ZahediSB16,DBLP:journals/iee/BorregoMCRG17}. 
While modern software ecosystems generate a wealth of artefacts, manually finding and synthesising relevant knowledge from these sources can be a time-consuming and friction-laden process~\cite{DBLP:journals/infsof/DingLTV14, capilla201610} for developers in enterprise environments.

\begin{figure}[!htbp]
    \centering
    \includegraphics[width=0.85\columnwidth]{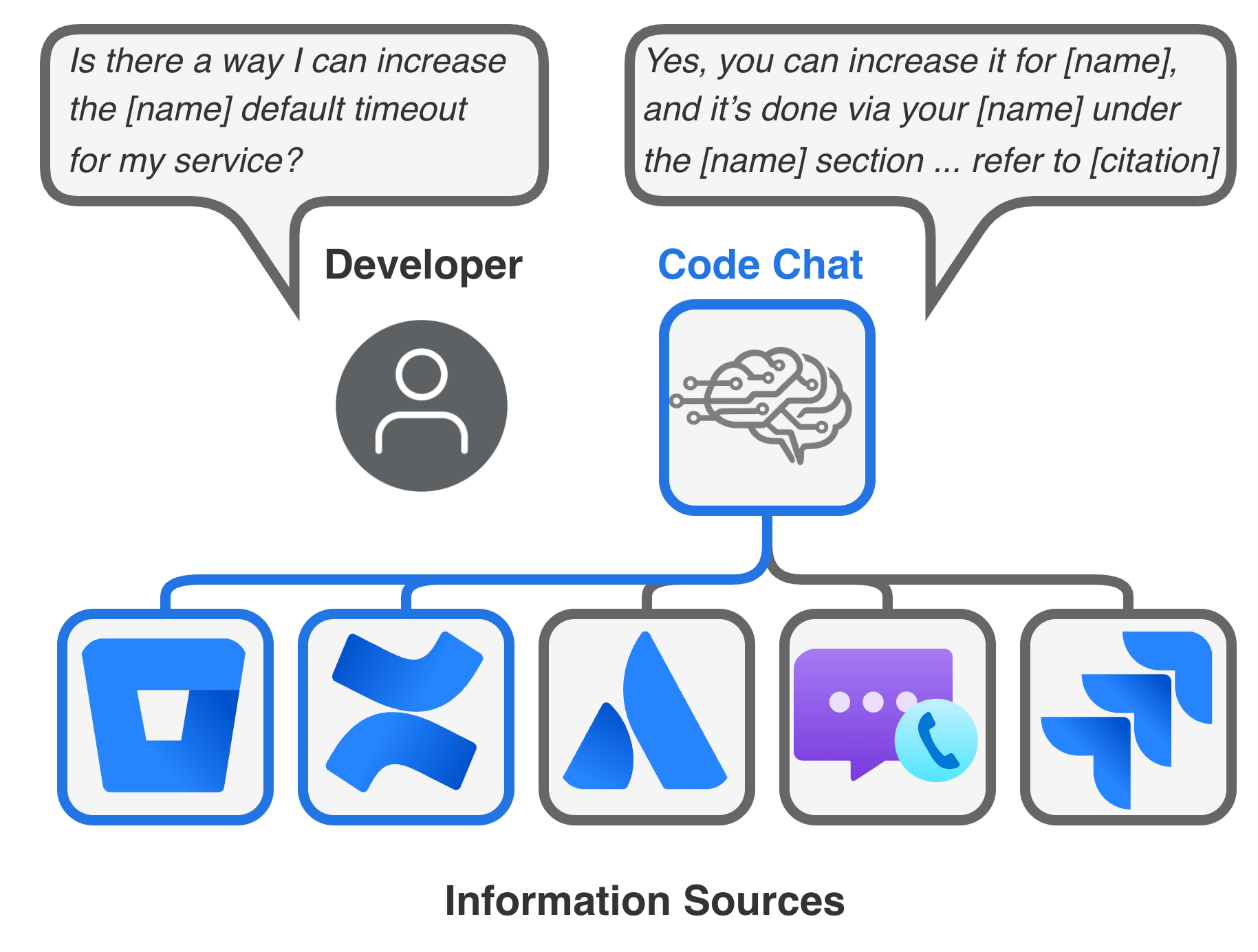}
    \caption{An Example Of Developer Q\&A with AI Agents}
    \label{fig:motivating_example}
\end{figure}

At Atlassian, AI agents such as \textbf{Rovo Chat} and \textbf{Rovo Dev} are provided to support development teams in navigating and operating within large-scale enterprise ecosystems. 
Rovo Chat is a general-purpose enterprise assistant built for broad, project-level support across diverse roles (e.g., program and product managers), whereas Rovo Dev is an agentic coding tool tailored for automating hands-on software engineering tasks, such as code planning, generation, revision and review.
However, we observed that our software developers naturally turn to both systems for a high volume of knowledge-seeking queries, extending their utility beyond their primary use cases.

To bridge this gap and better support developers’ complex, domain-specific queries, we developed \textbf{Code Chat}, an in-house Q\&A agent that integrates enhanced code search with unified access across a wide range of internal information sources, facilitating automated development-centric knowledge discovery in large scale enterprise environments.
Currently, the agent can search, retrieve, and synthesise information across a vast ecosystem, including internal codebases (e.g., Bitbucket), internal documentation (e.g., Confluence), and public developer documentation.\footnote{developer.atlassian.com}
Figure~\ref{fig:motivating_example} shows how developers utilise the system in practice.

Despite its fully capable of handling diverse, open-ended queries by leveraging information across our ecosystem, relying on a unguided approach, such as the agent's implicit tool selection process, is inefficient due to the sheer size of the search space. 
Instead, individual questions may rely on only a subset of these extensive information sources.
Yet, it remains unclear exactly what information the developers are seeking and how to optimise the system's efficiency accordingly. 
Understanding common query types and their required information sources in a large ecosystem helps us to better understand the information needs and better inform the agent design and improve overall performance.

In this study, we conducted an empirical investigation to systematically understand the specific information needs that developers have when working in our large scale
enterprise environment and explore a technique that guides the agent to efficiently navigate and synthesise knowledge across multiple information sources.  
We first conducted a thematic analysis to examine the nature of 300 developer queries sampled from live traffic to our AI agents, i.e., Rovo Chat, Rovo Dev and Code Chat.
Then, we conducted a manual analysis to better understand the information sources likely required to answer them.
Based on these findings, we developed an explicit source-inference routing layer to enhance the navigation of Code Chat in the large scale enterprise ecosystem.
We then evaluated the degree to which our agent correctly selects these sources through its native implicit tool selection process and the extent to which this can be improved with the dedicated routing layer.
Finally, we conducted an evaluation on the end-to-end efficiency of our agent, as well as the quality of its final answers after enhancing source-inference through integrating the dedicated routing layer.
To structure our study, we set out to address the following research questions:

\begin{enumerate}[label=\textbf{(RQ\arabic*}),leftmargin=*]
\item \textbf{\rqone} \\ 
Across these three AI agents, we found that 82\%–89\% of developer queries posed to our AI agents fall into three common categories. 
The categories are \textit{code search} at 26\%-45\%, followed by \textit{code understanding} at 22\%-32\%, as well as \textit{tooling and service knowledge} at 14\%-35\%.
Despite the different primary use cases of the AI agents, both Rovo Chat and Rovo Dev receive a substantial volume of development-centric knowledge seeking queries like Code Chat, highlighting the challenge in finding and synthesising relevant knowledge in the heterogeneous ecosystems of artefacts.

\item \textbf{\rqtwo}
% \textcolor{blue}{\textbf{(RQ2.1)}}
% We find that 78\% of developer queries are covered by three sets of information sources. 
% For example, 41\% solely require the code repository, 20\% require both the code repository and internal documentation, while 17\% require internal documentation and public developer documentation. 
% Generally, these map to \textit{code search}, \textit{code understanding}, and \textit{tooling and service knowledge}.
When inferring a set of information sources, our explicit routing layer achieves exact match and Jaccard similarity scores of 0.58 and 0.73 with Claude Sonnet 4.6, and 0.51 and 0.68 with Gemini 3.1 Pro, respectively.
The exact match results of the explicit routing layer  is 48\% and 30\% higher than using implicit tool selection whilst spending an additional cost of \$0.003 per question.
Using a dedicated routing layer with Gemini 3.1 Pro in our Code Chat agent can reduce overall latency by 37\% and cost by 41\%, while at the same time producing higher quality answers for 51.8\% of questions, compared to the baseline setting without an explicit router.
Using Claude Sonnet 4.6 as the router backbone  reduces overall latency by 55\% and cost by 70\%, while producing higher quality answers than the baseline setting for 42.9\% of questions.
These results highlights the substantial improvement and benefits of an explicit routing layer in efficiency and answer quality for our Q\&A AI agent.
% Although adopting a routing layer is clearly beneficial in practice, the choice of router backbone introduces a trade-off between achieving the greatest efficiency gains and maximising answer quality.
\end{enumerate}

\textbf{Contributions \& Novelty.}
To the best of our knowledge, this paper makes the following contributions:

\begin{itemize}
    \item An industry experience report presenting empirical findings from designing and deploying AI agents for developer Q\&A in large scale ecosystems.
    \item A qualitative analysis of developers' knowledge-seeking questions posed to AI agents in enterprise environments, characterising their underlying intents and the sets of information sources required to answer them.
    \item A comprehensive evaluation of a dedicated routing layer against the agent's native implicit tool selection process for enterprise-scale Q\&A agents, comparing source-inference accuracy of various state-of-the-art backbone models, as well as their impact on the end-to-end efficiency of the system and final answer quality.
\end{itemize}

\textbf{Paper Organisation.}
The paper is organised as follows.
Section~\ref{sec:related_work} discusses the related work.
Section~\ref{sec:codechat} introduces the Code Chat agent for developer Q\&A.
Section~\ref{sec:study design} presents the case study design.
Section~\ref{sec:results} shows the results of our experiments.
Section~\ref{sec:lessons} discusses implications of our results.
Section~\ref{sec:threats} discloses the threats to validity.
Finally, Section~\ref{sec:conclusion} draws the conclusion of our report.

\section{Related Work}
\label{sec:related_work}
This section discusses related work in knowledge management and Q\&A systems for software engineering contexts.

\subsection{Knowledge Management in Software Engineering}
Software engineering is fundamentally a knowledge intensive activity~\cite{DBLP:journals/infsof/DingLTV14}, where project success depends heavily on how effectively knowledge is created, shared, and applied throughout the development process~\cite{vasanthapriyan2015survey}.
Prior research~\cite{DBLP:journals/infsof/Tiwana04} has demonstrated that knowledge required in enterprise software engineering is highly heterogeneous, spanning multiple dimensions, including product requirements, software design, programming, development processes, and organisational context. 
To this end, effective integration across various sources of knowledge have been shown to yield statistically significant improvements in software design quality, defect density, and development efficiency, whereas limited access to such knowledge can hinder productivity by increasing the time required to understand a project~\cite{4755634,DBLP:journals/infsof/AnquetilOSD07}. 
Lack of knowledge also makes it more difficult for developers to fix bugs, reuse software components, and implement new features~\cite{DBLP:journals/tosem/MaalejTRK14}.

Traditionally, the practice of knowledge management is embedded throughout the software development life cycle, spanning requirements engineering, architectural design, implementation, testing, deployment, and maintenance~\cite{DBLP:journals/infsof/AurumDW08,DBLP:journals/infsof/AnquetilOSD07}. 
It is commonly supported by enterprise platforms that facilitate skills management, document management, data mining and recommendation, as well as communication and collaboration~\cite{vasanthapriyan2015survey,DBLP:journals/iee/BorregoMCRG17}.
In addition, software engineering tools such as code repositories, version control systems, and issue trackers provide complementary support~\cite{DBLP:journals/ijinfoman/ZahediSB16,DBLP:journals/tosem/MaalejTRK14}.
However, despite the wide variety of knowledge management systems in place, several challenges persist, including limited access and poor integration of information sources~\cite{DBLP:journals/infsof/Tiwana04,DBLP:journals/tosem/MaalejTRK14,sillito2008asking}, as well as inadequate support for complex query specifications and information discovery~\cite{DBLP:journals/tosem/MaalejTRK14}. 
These issues, together with the time-intensive process of manually searching, retrieving, and synthesising information from large volumes of heterogeneous data~\cite{vasanthapriyan2015survey,DBLP:journals/infsof/DingLTV14, capilla201610}, continue to hinder effective application of knowledge in enterprise software development.

\subsection{Q\&A Systems in Software Engineering}
In the past, Q\&A systems have been extensively studied in natural language processing and information retrieval, enabling users to extract targeted information from large scale corpora~\cite{zhang-etal-2023-survey-efficient,rogers2023qa,zaib2022conversational}. 
These methods have evolved from early retrieval-based~\cite{chen2017reading} approaches to modern neural~\cite{karpukhin-etal-2020-dense} and large language model systems~\cite{DBLP:conf/emnlp/KimPB24} that better capture semantic meaning.
The effectiveness of these approaches on open-domain datasets has motivated their extension to domain-specific settings such as software engineering.
Specifically, researchers have investigated Q\&A systems dedicated to retrieving and synthesising information from API documentation~\cite{tian2017apibot,choi-etal-2025-corac,li2018learning}, program language documentation~\cite{olewniczak2024question}, release documentation~\cite{khamsepour2026question}, requirements-related documentation~\cite{abualhaija2022coreqqa,yang2025evaluating}, open-source software repositories~\cite{du2019cocoqa,liu-wan-2021-codeqa-question,hu2025understanding,strich2024improving,peng2025swe,abedu2024synergizing,chen2025coreqa,chen-etal-2022-repo4qa}, and general software engineering knowledge-sharing platforms~\cite{li2024infibench,sagdic2024taxonomy,10298467}.
While these approaches have shown promising early results, they have so far only been evaluated on offline test sets involving open-source projects and have not been deployed in enterprise-scale environments with active software developers.

In large scale enterprise environments, the aforementioned approaches fall short of addressing fundamental knowledge management challenges~\cite{DBLP:journals/infsof/Tiwana04,DBLP:journals/tosem/MaalejTRK14,sillito2008asking}. 
Specifically, they assume single-source settings, where retrieval and synthesis are relatively straightforward and efficiency is not a primary concern. 
However, prior empirical studies have shown that knowledge seeking in practical software engineering spans multiple heterogeneous sources, each of which is substantially larger and more complex than those typically considered in experimental studies, thereby increasing the difficulty of search, retrieval, and synthesis~\cite{vasanthapriyan2015survey,DBLP:journals/iee/BorregoMCRG17,DBLP:journals/ijinfoman/ZahediSB16}.
These heterogeneous sources make it challenging to build a system that is efficient in terms of latency and computational cost, while still being able to deliver high quality answers.
To this end, we characterise the questions enterprise developers ask in practice, the sets of information sources required to answer them, and subsequently design and develop AI agents that can efficiently answer these questions while maintaining high answer quality across multiple heterogeneous, large-scale information sources.

\begin{figure}[!htbp]
    \centering
    \includegraphics[width=\columnwidth]{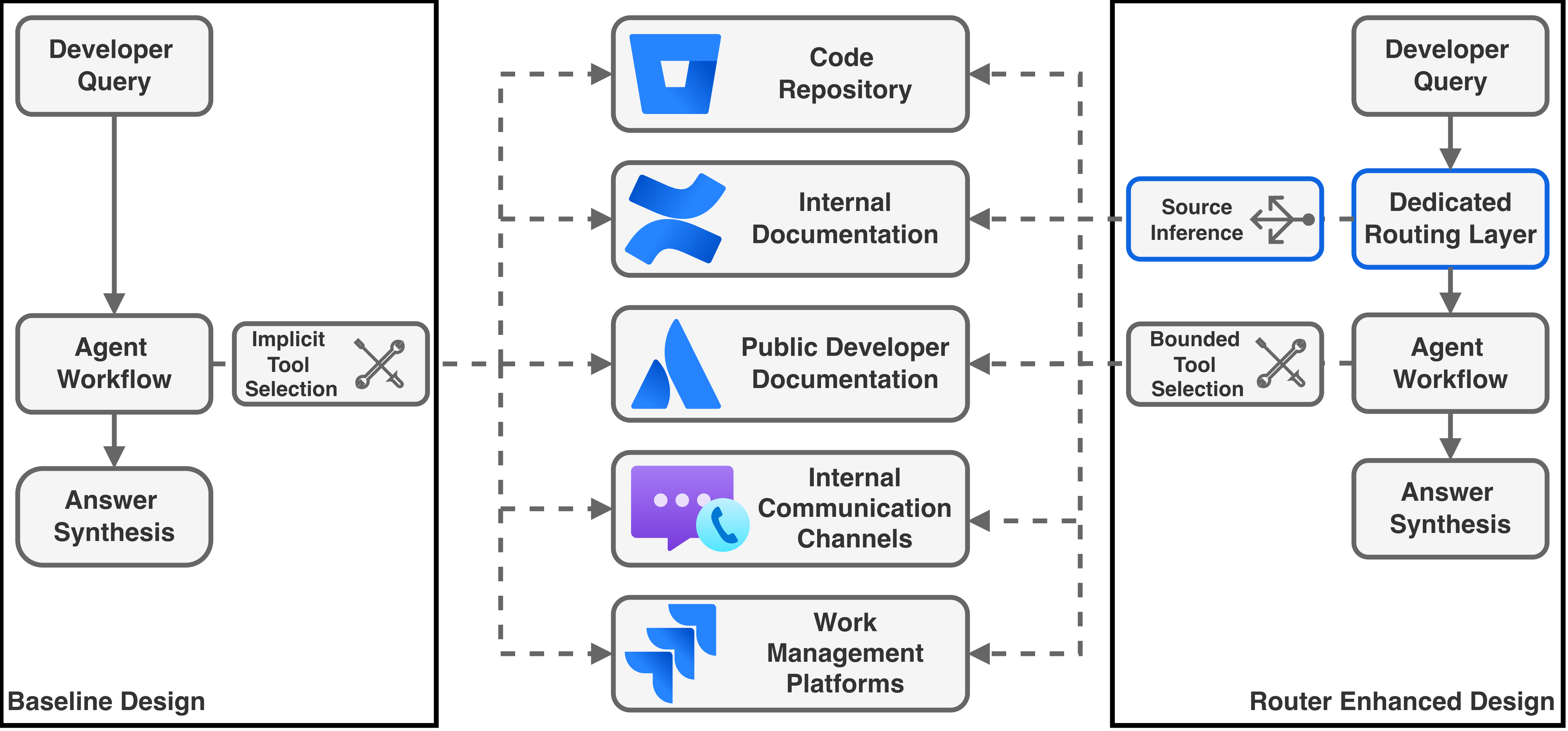}
    \caption{Code Chat Design with and without a Dedicated Routing Layer}
    \label{fig:codechat}
\end{figure}

\section{A Q\&A Agent for Development-Centric Knowledge Seeking in Enterprise Ecosystems}
\label{sec:codechat}
We now present Code Chat, our in-house AI agent dedicated for developer Q\&A.\footnote{The product is currently available exclusively for internal use at Atlassian.} 
Figure~\ref{fig:codechat} shows a high-level architecture of Code Chat operating both with and without a dedicated routing layer in its design.
The baseline design represents the original Code Chat which does not use a dedicated routing layer, while the \textit{router enhanced design} represents our new design with an explicit routing layer introduced in this paper.

\textbf{Baseline Design.}
We now discuss the workflow when Code Chat operates under the baseline design.
After receiving a developer query, we provide a structured system prompt that specifies the required tasks, such as query analysis, information retrieval, result evaluation, and response synthesis, while also exposing the set of tools for accessing enterprise-scale information sources at Atlassian.
The information sources have undergone semantic indexing, enabling agents to search and retrieve their contents through the use of integrated tools.
The agent then operates under a fully reactive design~\cite{DBLP:conf/iclr/YaoZYDSN023}, where decision-making and tool selection emerge implicitly. Its trajectory follows an iterative think, act, observe loop, continuing until it determines that sufficient information has been gathered to synthesise a response.
If it fails to identify relevant information within a specified number of agent turns, it may conclude that no pertinent information is currently available for the query.
Throughout this process, the agent has unrestricted access to the open set of information sources via its tools, enabling flexible and exploratory interaction.

\textbf{Router Enhanced Design.}
We now discuss the workflow when Code Chat operates under the newly introduced router enhanced design.
Different from the baseline design, the source selection process is externalised into the explicit routing layer, which alleviates this decision from the agent, allowing it to focus on the other complex tasks in its workflow.
After receiving a developer query, the dedicated routing layer, also powered by a state-of-the-art large language model, analyses the query and infers the set of information sources most likely to contain the relevant information.
This routing layer currently operates with a dedicated system prompt that provides high-level descriptions of the available information sources and guides the source-inference task.
After the routing layer provides a set of inferred information sources, the agent is given both the query and the selected sources in its system prompt.
Different from the baseline design, this structured system prompt is now dynamic, where the tools are exposed or hidden based on the inference results of the dedicated routing layer.
As a result, the decision making and tool selection is bounded during its think, act, and observe loop, where exploratory interaction outside of the permitted sources are not allowed.
Finally, the agent terminates the workflow once it determines that sufficient information has been gathered for answer synthesis, or that no relevant information can be obtained within the specified number of agent turns.
In this setting, the backbone model selected for the dedicated routing layer can be different from the one selected for the agent itself.

\begin{figure*}[!htbp]
    \centering
    \includegraphics[width=\textwidth]{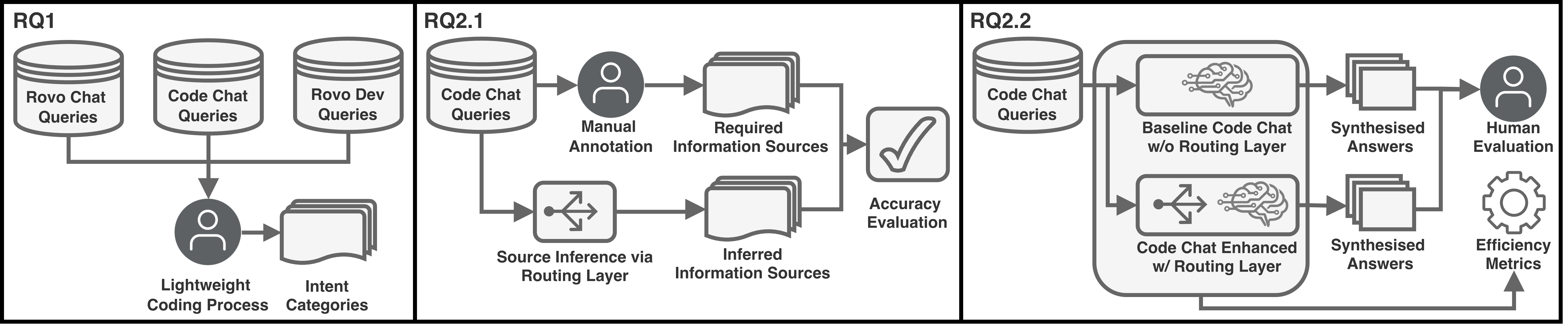}
    \caption{Overview of Our Case Study Design}
    \label{fig:study_design}
\end{figure*}

\section{Case Study Design}
\label{sec:study design}
In this section, we present the motivation for each of our research questions (RQs). 
We then describe our approach and evaluation methodology for addressing each RQ in this study.
Figure~\ref{fig:study_design} provides an illustrated overview of our study design.

\subsection{Research Questions}
\begin{enumerate}[label=\textbf{(RQ\arabic*}),leftmargin=*]
\item \textbf{\rqone} \\
While AI agents are increasingly used in large scale enterprise environments, it remains unclear to what extent developers use them for knowledge seeking and the nature of questions that emerge in practice.
Establishing this is an essential first step for understanding the information needs of active software developers and informing the design of effective Q\&A agents.

\item \textbf{\rqtwo} \\
Although Q\&A agents can be equipped with access to multiple heterogeneous information sources at the same time, not all are required for answering every developer query.
Relying on the agent’s native implicit tool selection process may therefore result in inefficient computation over a large search space.
Furthermore, it is also unclear whether explicit source-inference can improve the agent's overall Q\&A performance.
Hence, we formulate the following two sub questions to structure our analysis:
\begin{enumerate}[label=\textbf{(RQ2.\arabic*}),leftmargin=*]
\item \rqtwoOne 
\item \rqtwoTwo
\end{enumerate}

% set out to investigate whether the required information sources can be explicitly inferred in advance via a dedicated routing layer (\textbf{RQ2.1}).
% % , and whether this is more accurate than the agent's implicit tool selection process.
% % \textcolor{blue}{\textbf{(RQ2.2)}} 
% including efficiency in terms of latency and cost, as well as final answer quality. 
% Hence, we investigate  (\textbf{RQ2.2}).
\end{enumerate}

\subsection{Examining the Nature of Developer Questions Posed to AI Agents in an Enterprise Ecosystem}
To answer RQ1, we manually analysed the intent of developer queries. 
To do so, we first sampled 300 queries posed by developers at Atlassian to our three AI agents: Rovo Chat, Rovo Dev, and Code Chat. 
To ensure the balance of the data, we sampled 100 queries from each agent, which provides a 95\% confidence interval with a maximum margin of error of $\pm$10 percent for the population proportion.
We then conducted a lightweight coding process to analyse the intent behind the queries developers posed to our three AI agents.
During the coding process, we iteratively grouped the queries into higher-level themes following a four-step procedure.

\begin{enumerate}
    \item The first author characterised each query based on their intent into concise summaries.
    \item The first author grouped the queries based on thematic similarities of their summaries.
    \item The second author reviewed the groups and raised any disagreements with the first author. When disagreements could not be resolved by the first two authors, the third author examined the discrepancies and facilitated discussion until a consensus was reached.
    \item The first author refined the groups according to the agreed-upon resolutions.
\end{enumerate}

Steps 2-4 were iterated for two rounds, after which no new groups emerged.
Finally, the second author validated all samples to confirm the correctness of the groupings.
All manual coders possessed relevant experience: the first two had over 5 and 10 years of professional software development experience, respectively, whilst the third had extensive experience in software engineering research.

\subsection{Comparing Implicit Tool-Selection and Dedicated Routing Layers in Terms of Source-Inference Accuracy}
To answer RQ2.1, we first manually identify the sources that are most likely to contain the information required to answer each developer query.
We considered five information sources that are available to developers within Atlassian, i.e., code repositories in BitBucket, internal documentation in Confluence, public developer documentation,\footnote{developer.atlassian.com} internal communication channels in Slack and work management platforms in Jira.
To account for queries beyond these sources, we also included general knowledge and non-query as additional categories.
If the query pertains to general software engineering knowledge rather than company-specific information, it is categorised as general knowledge.
If the user input does not constitute a question about software knowledge, such as an irrelevant query intended for a generic chatbot or a command intended for a task-oriented agent, it is categorised as non-query.

For each query, we annotated the open set of information sources that are most likely to contain the relevant information.
A given query may require information from one or more of the five sources.
Since Rovo Chat and Rovo Dev are not dedicated to the specific use case of development-centric Q\&A, we focus on 100 developer queries collected from our Code Chat tool which were collected from the first month of live traffic.
% and manually annotate the required information sources for 100 queries.
%  to 
Since RQ2.2 requires our software developers to evaluate the effects of different source-inference methods on final answer quality (see Section \ref{sec:quality-evaluation}), this sample size helps manage evaluator fatigue while enabling more accurate and consistent results.
To identify the relevant information sources for a query the first two authors independently annotated all samples across three rounds, where discrepancies were discussed and resolved after each round.
When agreement could not be reached, the third author examined the discrepancies to achieve a consensus. 
A substantial inter-rater agreement (Cohen’s $\kappa$ = 0.78) was achieved in the final round.

These 100 queries were used to evaluate source-inference accuracy under Code Chat’s native implicit tool selection process, and to compare it against our new design, which explores eight state-of-the-art models as alternative routing layers.
These router backbones are drawn from the Gemini, Claude, and GPT model families.
In this study, we used Claude Sonnet 4.6 as the backbone model for Code Chat itself. 
As such, we evaluated accuracy of the implicit tool selection process by recording the sets of information sources associated with the tools chosen through Claude Sonnet 4.6’s unguided decisions in the trajectory.
To evaluate the accuracy of the dedicated routing layer, we considered the set of information sources it directly infers.
Specifically, we employed a consistent zero-shot system prompt for explicit source-inference across all backbone models and recorded the sets of information sources inferred by each of them.
In all experiments with the dedicated routing layer, we set the lowest temperature and reasoning effort available in the API of each backbone model.

\textbf{Evaluation Metrics:} As a developer query may involve a set of relevant information sources, we measured accuracy based on exact match (EM) and average Jaccard similarity (JS).
The exact match metric measures the proportion of the queries for which the inferred set of information sources exactly matches the manually annotated set, it can be formalised by the following equation.

\begin{equation}
\frac{1}{N} \sum_{i=1}^{N} \mathbb{I}(A_i = B_i)
\end{equation}

Where $A_i$ and $B_i$ represents the inferred and annotated set, and $N$ represents the number of queries.
The $\mathbb{I}(\cdot)$ operator evaluates to 1 if the two sets are identical and 0 otherwise.

Since exact match imposes a strict criterion, we also used average Jaccard similarity to measure the degree of partial overlap between the inferred and annotated sets.
This lenient metric can be formalised by the following equation.

\begin{equation}
\frac{1}{N} \sum_{i=1}^{N} \frac{|A_i \cap B_i|}{|A_i \cup B_i|}
\end{equation}

Where $A_i$ and $B_i$ represents the inferred set and annotated set, and $N$ represents the number of the queries.

In addition, we also measured the efficiency overhead introduced by the routing layer i.e., median latency, token usage, and API query cost. 
The former reflects added response delay, while the latter two quantify computational and financial cost.

\subsection{Evaluating the Effects of Dedicated Source-Inference Routing on the Overall Performance of the Agent}
\label{sec:quality-evaluation}

To answer RQ2.2, we compared Code Chat both with and without the integrated routing layer in terms of overall performance.
Our evaluation focused on the end-to-end efficiency of the system, as well as the quality of the final answer.
In terms of efficiency metrics, we report median latency, trajectory-level token usage, agent turns, tool calls, and API query costs.
These metrics reflect delay to the final response, as well as the total computational and financial cost of answering each question.

\begin{figure}[!htbp]
    \centering
    {\color{black}
    {\includegraphics[width=\columnwidth]{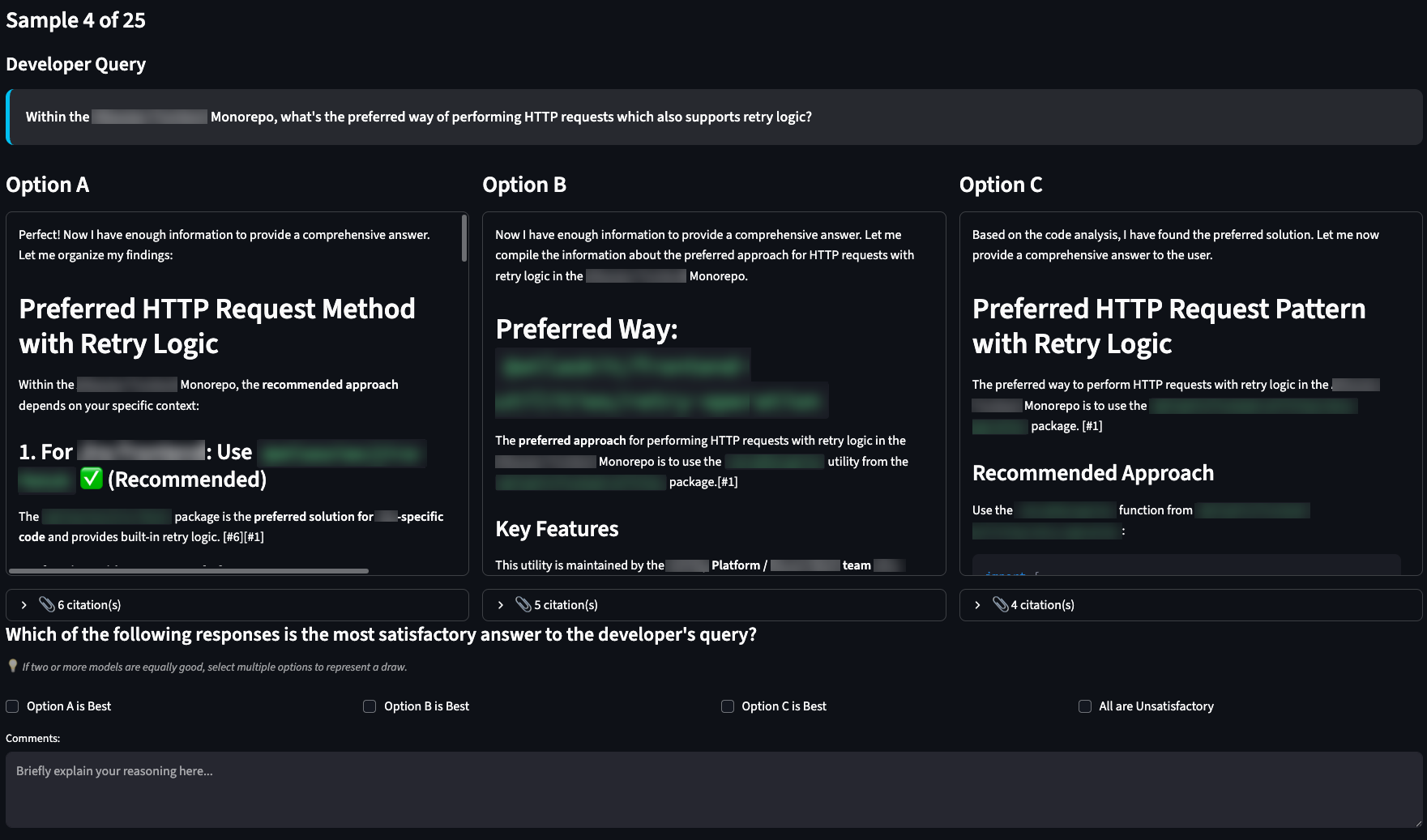}}
    }
    \caption{Our Internal Human Evaluation Platform}
    \label{fig:arena}
\end{figure}

To evaluate final answer quality, we conducted a human evaluation with our software developers using an internally developed platform that was inspired by Chatbot Arena~\cite{pmlr-v235-chiang24b} (Figure~\ref{fig:arena}).
For each sample, we presented the original query along with anonymised responses from Code Chat in the two settings: (i) without a routing layer, and (ii) with a routing layer using 
the two best-performing backbone models from RQ2.1.
For each sample, they answered the question ``\textit{Which of the following responses is the most satisfactory answer to the developer's query?}'' by either selecting one or more of the final answers, or by indicating that none of the responses are satisfactory.
If multiple final answers are chosen, they are treated as equally optimal, registering as a win for all settings. 

For this experiment, we ran all three Code Chat settings on the same 100 queries used in RQ2.1 and collected both the efficiency metrics and final answers for each run.
In total, we generated 300 answers.  
Seven software engineers with between 5-14 years of experience participated in the human evaluation.
The queries were randomly assigned into balanced subsets of 25, where each subset received at least two independent evaluations. 
Some engineers evaluated multiple subsets depending on availability.
To mitigate fatigue, each subset was further divided into four equal blocks that took on average 12--13 minutes to complete.
A 5-10 minute break was given between blocks. 
Each developer evaluated at most one subset per day. 
To reduce potential bias, the order of queries and anonymised responses were randomised for each evaluator.
Similar to Chatbot Arena, we ranked the settings using a Bradley-Terry model via logistic regression~\cite{bradley1952rank}. 
Specifically, the human evaluations are expanded into weighted pairwise comparisons, where decisive wins are weighted 1.0, ties are split into two observations weighted 0.5 each, and non-selections are discarded. 
The resulting logistic regression coefficients are converted into Elo scores, anchored at 1K for the no-routing baseline~\cite{elo1967proposed}, along with aggregate win rates.

\section{Case Study Results}
\label{sec:results}
We now present the results for each research question.

\begin{table*}[!htbp]
\centering
\caption{The Types of Questions that Enterprise Software Developers Asked AI Agents.}
\label{tab:categories}
\renewcommand{\arraystretch}{1.15}
\begin{tabular}{|p{0.66\textwidth}|r r r|r|}
\hline
\rowcolor{rowgrey}
\cellcolor{rowgrey}\rule{0pt}{4.2ex}\textbf{Type} &
\multicolumn{1}{c}{\cellcolor{rowgrey}\shortstack{\rule{0pt}{2.6ex}\textbf{RC}\\(\textit{n}=100)}} &
\multicolumn{1}{c}{\cellcolor{rowgrey}\shortstack{\rule{0pt}{2.6ex}\textbf{RD}\\(\textit{n}=100)}} &
\multicolumn{1}{c|}{\cellcolor{rowgrey}\shortstack{\rule{0pt}{2.6ex}\textbf{CC}\\(\textit{n}=100)}} &
\multicolumn{1}{c|}{\cellcolor{rowgrey}\shortstack{\rule{0pt}{2.6ex}\textbf{Total}\\(\textit{n}=300)}} \\ \hline
\textbf{Code Search} - Queries for locating specific code implementations both within and across repositories, locating repositories and their documentation, or retrieving related artefacts e.g., past commits and PRs. & 26 & 37 & 45 & 108 (36\%) \\
\rowcolor{rowgrey}[\tabcolsep][\tabcolsep]
\textbf{Code Understanding} - Queries to comprehend code functionality and implementation rationale, project architecture, socio-technical ownership, past incidents, and team-specific software development practices. & 28 & 32 & 22 & 82 (27\%) \\
\textbf{Tooling and Service Knowledge} - Queries seeking details on the internal tech stack, documentation and versioning for internal libraries, platform capabilities, service integrations, and API specifications. & 35 & 14 & 15 & 64 (21\%) \\
\rowcolor{rowgrey}[\tabcolsep][\tabcolsep]
\textbf{Product Knowledge} - Queries about the features, configuration, releases, or deprecation of software products owned or maintained by a different engineering team within the company. & 9 & 1 & 9 & 19 (\phantom{1}6\%) \\
\textbf{General Knowledge} - Queries pertaining to broad, non-company-specific software engineering topics, such as the usage of external open-source software or widely adopted third-party services. & 2 & 10 & 1 & 13 (\phantom{1}4\%) \\
\rowcolor{rowgrey}[\tabcolsep][\tabcolsep]
\textbf{Non-Query} - User input does not constitute a question about software engineering knowledge. & 0 & 6 & 8 & 14 (\phantom{1}5\%) \\ \hline
\multicolumn{5}{l}{RC=Rovo Chat, RD=Rovo Dev, CC=Code Chat}
\end{tabular}
\end{table*}

\subsection{\textbf{(RQ1)} \rqone}

Table~\ref{tab:categories} shows the distributions of types of questions developers ask our AI agents.
The queries can be grouped into six high-level categories: (1) \textit{code search}, (2) \textit{code understanding}, (3) \textit{internal tooling and service knowledge}, (4) \textit{product knowledge}, (5) \textit{general knowledge}, and (6) \textit{non-query}.
In general, we find that code search, code understanding, as well as internal tooling and service knowledge are the most frequent categories, across all studied AI agents.
They account for 89\%, 83\%, and 82\% of queries sampled from Rovo Chat, Rovo Dev, and Code Chat, respectively.
Specifically, code search is the most frequent type of query received by Rovo Dev and Code Chat (37\% and 45\%, respectively), whereas internal tooling and service knowledge is the most common category for Rovo Chat (35\%).
In contrast, all three AI agents receive fewer queries related to product knowledge, general knowledge, and non-query, with each category accounting for 10\% or less of total queries.
These results show that both Rovo Chat and Rovo Dev receive a substantial volume of complex knowledge-seeking queries from developers despite the different primary use cases of the AI agents.
This highlights the widespread challenge of finding and synthesising relevant knowledge within heterogeneous ecosystems.
We now discuss each high-level category in detail using real examples.

The \textbf{code search} category contains scenarios where the developer is looking for specific code implementations or code related artefacts.
This includes searches for code implementations both within a single repository e.g., ``\textit{Can you look through the [name] repository and show me the specific file where a message is scheduled}'', and across multiple repositories e.g., ``\textit{Find out which repositories contain the [name] skill}''.
In some cases, the developer is asking for an implementation suggestion which requires localising the relevant code e.g., ``\textit{How do I remove styled components from [name] Frontend in the [name] Monorepo}''.
In other cases, they are inquiring about the location of an entire repository, as well as the corresponding documentation e.g., ``\textit{Is a feature gap in the [name] server ..., and where can I find the repository and guides to implement it myself}''.
In terms of related artefacts, developers may use natural language descriptions to search for past commits and pull requests e.g., ``\textit{Find the commit about [developer name] adding the sharing context to events}'' and ``\textit{Give me a summary of the changes made by [developer name] in this codebase related to the [name] project}''.
This category represents 26\%, 37\%, and 45\%, of queries posed to Rovo Chat, Rovo Dev, and Code Chat, respectively.

The \textbf{code understanding} category contains scenarios where the developer wants to understand code functionality, project-related details and internal software development practices.
This includes developers trying to understand the code's functionality and reasons behind certain implementation decisions e.g., ``\textit{What happens if I pass vs fail the feature flag}'' and ``\textit{Why use an object rather than just plain boolean?
}''.
In some cases, they require an overview of the project's purpose or high-level architecture e.g., ``\textit{Explain to me the purpose of the [name] repo}'' and ``\textit{Provide me with an overview of the [name] repo, its dependencies and main functions}''.
In other cases, the queries are socio-technical, where developers want to understand code or project-level ownership e.g, ``\textit{Who committed this line}'' and ``\textit{I'm getting error ..., which team should I reach out to}''.
In terms understanding the project's history, developers may also want to investigate past incidents e.g., ``\textit{I found a vulnerability for [name], can you find any precedents?}''.
Finally, newcomers often ask questions related to the team's software development practices, as well as their established code conventions e.g, ``\textit{Based on the Git log of this project, is it common to merge from a Jira issue branch multiple times to master, or does it tend to be one pull request from the branch}'' and ``\textit{Within the [name] monorepo, what's the preferred way of performing HTTP requests which also supports retry logic}''.
This category represents 28\%, 32\%, and 22\%, of queries posed to Rovo Chat, Rovo Dev, and Code Chat, respectively.

The \textbf{tooling and service knowledge} category contains scenarios where the developer wants to understand details regarding the internal libraries, systems, and platforms.
This includes requests for high-level overviews of the organisation's tech stack e.g, ``\textit{List the different languages used in [name]}'',  internal libraries e.g, ``\textit{It looks like [library name] is in maintenance mode. Is there a more updated version we should use or is this the best package}'', and platforms e.g., ``\textit{Is there a plan to release [name] service for internal employee use}''.
In some cases, developers require more detailed information on the usage of internal libraries and platforms e.g., ``\textit{Where are the docs for new [name] usage}''.
In other cases, developers need a detailed understanding of service integration e.g., ``\textit{Is there a way I can increase the [name] default timeout for my service}''.
Given that internal platforms commonly expose functionality through API endpoints, developers frequently seek API details, both for instructions on correct usage and for troubleshooting issues, e.g., ``\textit{For [name] ingestion, what's the [name] payload definition}'' and ``\textit{Getting a HTTP 400 from this fetch request ... what are potential causes}''.
This category represents 35\%, 14\%, and 15\%, of queries posed to Rovo Chat, Rovo Dev, and Code Chat, respectively.

The \textbf{product knowledge} category contains scenarios where the developer wants to understand details regarding the company's own software products.
These developers are typically from a different engineering team that is not responsible for that particular component of the software product, and are often evaluating or trialing the product themselves as end users.
Often, the intent is to understand product features and their usage, e.g., ``\textit{Is there an equivalent [name] feature in [product name]}'' and ``\textit{How do I configure [name] to grant permanent access to basic tools}''.
In other cases, developers are inquiring about the release and deprecation of product features,  e.g., ``\textit{Is [product name] tool integration no longer supported? It was available previously but the [name] metadata is now missing}''.
This category represents 9\%, 1\%, and 9\%, of queries posed to Rovo Chat, Rovo Dev, and Code Chat, respectively.

The \textbf{general knowledge} category contains scenarios where the developer is asking questions pertaining to general software engineering knowledge, rather than information that is specific to the company's internal ecosystem.
These questions typically concern either open-source software or proprietary services that are widely used, e.g., ``\textit{What metrics represent the cpu per container usage on gVisor}'' and ``\textit{Is there a default limit on how many events a microservice can consume in parallel from an SQS queue}''.
This category represents 2\%, 10\%, and 1\%, of queries posed to Rovo Chat, Rovo Dev, and Code Chat, respectively.
Finally, the \textbf{non-query} category captures user inputs that are either unrelated to software engineering or do not constitute knowledge seeking queries.
This type of usage is considered out-of-scope for a dedicated Q\&A agent, and represents 0\%, 6\%, and 8\%, of queries posed to Rovo Chat, Rovo Dev, and Code Chat, respectively.

\summary{
Overall, both Rovo Chat and Rovo Dev receive many development-centric queries, highlighting the need for a dedicated Q\&A agent like Code Chat.
Most queries that developers ask these AI agents (82\%–89\%) fall into three categories: code search, code understanding, as well as tooling and service knowledge.
}

\subsection{(RQ2) \rqtwo}

\begin{figure}[!htbp]
    \centering
    \includegraphics[width=\columnwidth]{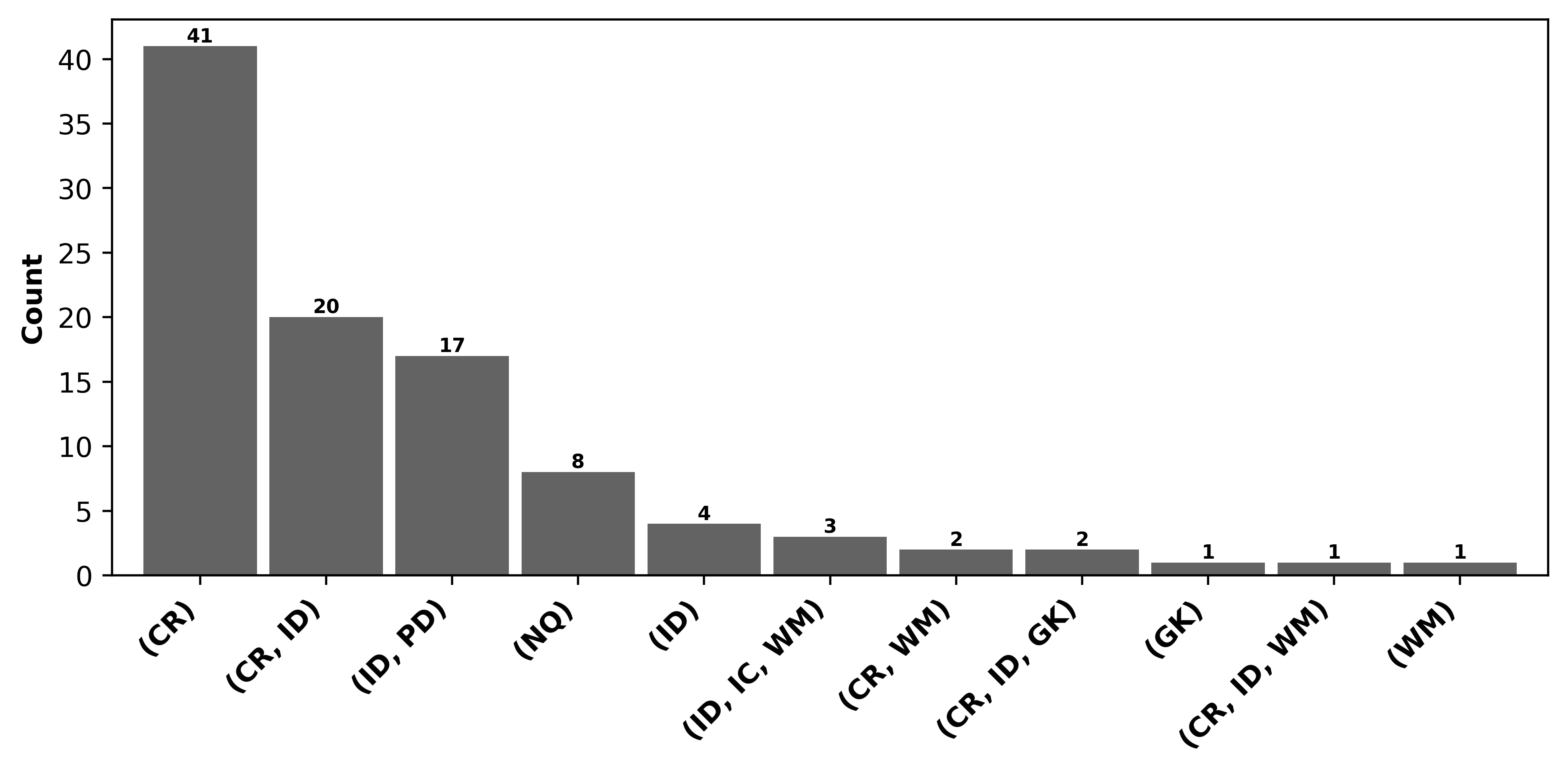}
    \caption{Sets of Information Sources Required to Answer the Questions Posed to Code Chat. CR: Code Repository, ID: Internal Documentation, PD: Public Developer Documentation, IC: Internal Communication Channel, WM: Work Management Platform, GK: General Knowledge, NQ: Non-Query}
    \label{fig:codechat_sources}
\end{figure}

(\textbf{RQ2.1)} Figure~\ref{fig:codechat_sources} illustrates the sets of manually annotated information sources that are likely required to answer questions from Code Chat’s first month of live traffic.
These serve as approximate ground-truth labels for identifying strong router backbones to be included in the end-to-end evaluation.

\begin{table}[!htbp]
\centering
\caption{Comparing Source-Inference Accuracy and Efficiency Overhead of Backbone Models for the Routing Layer}
\label{tab:inference}
\resizebox{\columnwidth}{!}{%
\begin{tabular}{|l|rrrrrr|}
\hline
\rowcolor[HTML]{EFEFEF} 
\textbf{Router Backbone} & \multicolumn{1}{c}{\cellcolor[HTML]{EFEFEF}\textbf{EM}} & \multicolumn{1}{c}{\cellcolor[HTML]{EFEFEF}\textbf{JS}} & \multicolumn{1}{c}{\cellcolor[HTML]{EFEFEF}\textbf{\begin{tabular}[c]{@{}c@{}}Latency \\ (ms)\end{tabular}}} & \multicolumn{1}{c}{\cellcolor[HTML]{EFEFEF}\textbf{\begin{tabular}[c]{@{}c@{}}Input \\ Tokens\end{tabular}}} & \multicolumn{1}{c}{\cellcolor[HTML]{EFEFEF}\textbf{\begin{tabular}[c]{@{}c@{}}Output \\ Tokens\end{tabular}}} & \multicolumn{1}{c|}{\cellcolor[HTML]{EFEFEF}\textbf{\begin{tabular}[c]{@{}c@{}}Cost \\ (\$USD)\end{tabular}}} \\ \hline
\rowcolor[HTML]{FFFFFF} 
Implicit Tool Selection & \multicolumn{1}{l}{\cellcolor[HTML]{FFFFFF}0.39} & \multicolumn{1}{l}{\cellcolor[HTML]{FFFFFF}0.61} & \multicolumn{1}{c}{\cellcolor[HTML]{FFFFFF}-} & \multicolumn{1}{c}{\cellcolor[HTML]{FFFFFF}-} & \multicolumn{1}{c}{\cellcolor[HTML]{FFFFFF}-} & \multicolumn{1}{c|}{\cellcolor[HTML]{FFFFFF}-} \\ \hline
\rowcolor[HTML]{EFEFEF} 
Gemini 3.1 Pro & \cellcolor[HTML]{EFEFEF}{\ul 0.51} & {\ul 0.68} & 4,584 & \cellcolor[HTML]{EFEFEF}{\ul 620} & \cellcolor[HTML]{EFEFEF}149 & 0.0030 \\
\rowcolor[HTML]{FFFFFF} 
Gemini 3 Flash & \cellcolor[HTML]{FFFFFF}0.47 & 0.66 & 854 & {\ul 620} & \textbf{4} & \textbf{0.0002} \\
\rowcolor[HTML]{EFEFEF} 
Claude Opus 4.6 & \cellcolor[HTML]{EFEFEF}0.45 & 0.64 & 1,129 & \cellcolor[HTML]{EFEFEF}658 & \cellcolor[HTML]{EFEFEF}7 & 0.0035 \\
\rowcolor[HTML]{FFFFFF} 
Claude Sonnet 4.6 & \cellcolor[HTML]{FFFFFF}\textbf{0.58} & \textbf{0.73} & 820 & 658 & 7 & 0.0021 \\
\rowcolor[HTML]{EFEFEF} 
Claude Haiku 4.5 & \cellcolor[HTML]{EFEFEF}0.43 & 0.64 & \textbf{639} & 657 & 7 & 0.0007 \\
\rowcolor[HTML]{FFFFFF} 
GPT 5.2 & \cellcolor[HTML]{FFFFFF}0.50 & 0.66 & {\ul 652} & \textbf{595} & {\ul 6} & 0.0011 \\
\rowcolor[HTML]{EFEFEF} 
GPT 5 Mini & \cellcolor[HTML]{EFEFEF}0.47 & 0.64 & 2,634 & \textbf{595} & 193 & 0.0005 \\
\rowcolor[HTML]{FFFFFF} 
GPT 5 Nano & \cellcolor[HTML]{FFFFFF}0.37 & 0.58 & 5,341 & \textbf{595} & 613 & {\ul 0.0003} \\ \hline
\multicolumn{7}{l}{\textbf{Best Performance}, {\ul Second Best Performance}} 
\end{tabular}
}
\end{table}

Table~\ref{tab:inference} compares both the source-inference accuracy and efficiency overhead of state-of-the-art backbone models for the dedicated routing layer.
In terms of accuracy, we find that Claude Sonnet 4.6 and Gemini 3.1 Pro are the two highest performing models.
Claude Sonnet 4.6 achieves an EM of 0.58 and a JS of 0.73, compared to Gemini 3.1 Pro, which achieves 0.51 and 0.68, respectively.
Against the agent's implicit tool selection process without a routing layer, the increase in accuracy by the top performing model is significant, at $\Delta0.19$ and $\Delta0.12$, respectively.
The fact that the underlying backbone of Code Chat itself is also Claude Sonnet 4.6 highlights the effectiveness of the routing-layer design, particularly the importance of guided, explicit source selection.

In terms of efficiency overhead, we find that Claude Sonnet 4.6 is both faster ($\Delta3,764$ ms) and cheaper ($\Delta0.0009$) than Gemini 3.1 Pro.
This is largely due to the difference in output tokens used ($\Delta142$).
Overall, selecting the backbone model for the routing layer represents a critical design decision.
Not only are the efficiency gaps substantial, with maximum latency differences reaching up to $\Delta 3,945$ ms and cost differences up to $\Delta\$0.0033$ USD, but the worst performing candidate may even underform against implicit tool selection in terms of source-inference accuracy.
Since the manual annotations of information sources are only approximations of the ground truth, we include the two best-performing backbones in the end-to-end evaluation to measure their effect on overall agent performance during developer Q\&A when deployed.

\summary{
The routing layer, which enables explicit source selection, substantially improves source-inference accuracy compared to implicit tool selection.
In terms of backbone models for the routing layer, Claude Sonnet 4.6 and Gemini 3.1 Pro are top performers, achieving EM/JS of 0.58/0.73 and 0.51/0.68, respectively.
This represents a $\Delta0.19$/$\Delta0.12$ increase in accuracy over the baseline.
}

\begin{table*}[!htbp]
\centering
\caption{Comparing Overall Performance of Code Chat Under Different Settings}
\label{tab:final_result}
\resizebox{\textwidth}{!}{%
\begin{tabular}{|l|c|crr|llllll|}
\hline
\rowcolor[HTML]{EFEFEF} 
\cellcolor[HTML]{EFEFEF} & \cellcolor[HTML]{EFEFEF} & \multicolumn{3}{c|}{\cellcolor[HTML]{EFEFEF}\textbf{Win Rate (Against)}} & \multicolumn{6}{c|}{\cellcolor[HTML]{EFEFEF}\textbf{Efficiency}} \\
\rowcolor[HTML]{EFEFEF} 
\multirow{-2}{*}{\cellcolor[HTML]{EFEFEF}\textbf{Approach}} & \multirow{-2}{*}{\cellcolor[HTML]{EFEFEF}\textbf{Elo}} & \textbf{Baseline} & \multicolumn{1}{l}{\cellcolor[HTML]{EFEFEF}\textbf{Gem 3.1}} & \multicolumn{1}{l|}{\cellcolor[HTML]{EFEFEF}\textbf{Sonn 4.6}} & \multicolumn{1}{c}{\cellcolor[HTML]{EFEFEF}\textbf{\begin{tabular}[c]{@{}c@{}}Latency \\ (min)\end{tabular}}} & \multicolumn{1}{c}{\cellcolor[HTML]{EFEFEF}\textbf{\begin{tabular}[c]{@{}c@{}}Input \\ Tokens\end{tabular}}} & \multicolumn{1}{c}{\cellcolor[HTML]{EFEFEF}\textbf{\begin{tabular}[c]{@{}c@{}}Output \\ Tokens\end{tabular}}} & \textbf{\begin{tabular}[c]{@{}l@{}}Agent\\ Turns\end{tabular}} & \textbf{\begin{tabular}[c]{@{}l@{}}Tool\\ Calls\end{tabular}} & \multicolumn{1}{c|}{\cellcolor[HTML]{EFEFEF}\textbf{\begin{tabular}[c]{@{}c@{}}Cost \\ (\$USD)\end{tabular}}} \\ \hline
\rowcolor[HTML]{FFFFFF} 
w/o Router (Baseline) & \multicolumn{1}{l|}{\cellcolor[HTML]{FFFFFF}{\ul 1000}} & - & 48.2\% & 57.1\% & 3.53 & 362,505 & 4,243 & 30 & 24 & 1.15 \\ \hline
\rowcolor[HTML]{EFEFEF} 
w/ Gemini 3.1 Pro Router (Gem 3.1) & \multicolumn{1}{r|}{\cellcolor[HTML]{EFEFEF}\textbf{1012}} & \multicolumn{1}{r}{\cellcolor[HTML]{EFEFEF}51.8\%} & \multicolumn{1}{c}{\cellcolor[HTML]{EFEFEF}-} & 58.8\% & {\ul 2.23 (-37\%)} & {\ul 207,515 (-43\%)} & {\ul 3,117 (-27\%)} & {\ul 18 (-40\%)} & {\ul 15 (-38\%)} & {\ul 0.67 (-41\%)} \\ \hline
\rowcolor[HTML]{FFFFFF} 
w/ Claude Sonnet 4.6 Router (Sonn 4.6) & \multicolumn{1}{r|}{\cellcolor[HTML]{FFFFFF}951} & \multicolumn{1}{r}{\cellcolor[HTML]{FFFFFF}42.9\%} & 41.2\% & \multicolumn{1}{c|}{\cellcolor[HTML]{FFFFFF}-} & \textbf{1.58 (-55\%)} & \textbf{102,710 (-72\%)} & \textbf{2,358 (-44\%)} & \textbf{12 (-60\%)} & \textbf{\phantom{1}9 (-63\%)} & \textbf{0.34 (-70\%)} \\ \hline

\multicolumn{11}{l}{\textbf{Best Performance}, {\ul Second Best Performance}} 
\end{tabular}
}
\end{table*}

(\textbf{RQ2.2)} Table~\ref{tab:final_result} presents the overall performance of Code Chat, comparing designs both with and without the integrated routing layer.
We experiment with two separate implementations of the integrated routing layer i.e., either using Claude Sonnet 4.6 or Gemini 3.1 Pro as the backbone model.

Overall, we find that Code Chat with Gemini 3.1 Pro as its router backbone Pareto-dominates the baseline setting both in terms of overall efficiency and final answer quality.
In terms of latency, this setting reduced the median response time from 3.53 minutes down to 2.23 minutes, corresponding to a 37\% decrease.
This is primarily driven by fewer information sources being explored, as indicated by the 38\% reduction in tool calls and 40\% decrease in agent turns.
With fewer information sources to traverse and synthesise, the number of agent calls is also reduced, leading to a 43\% decrease in input tokens and 27\% decrease in output tokens over the course of the trajectory.
As a result, the cost savings amount to a median reduction of 41\% in API cost per query. 

In terms of final answer quality, this setting yielded the strongest overall performance, with an Elo score of 1,012.
Specifically, it produced higher quality answers than the baseline setting in 51.8\% of comparisons, while also outperforming the router setting with Claude Sonnet 4.6 as its backbone in 58.8\% of comparisons.
These findings suggest that the Gemini 3.1 Pro–powered routing layer effectively identified and selected source sets containing relevant information while filtering out irrelevant sources that would otherwise degrade baseline performance or incur unnecessary latency, computational, and financial costs during traversal.

For Code Chat with Claude Sonnet 4.6 as the router backbone, it delivered the most aggressive efficiency gains, while still achieving a comparable answer quality.
In terms of efficiency, this setting achieved the fastest response time at 1.58 minutes, representing a 55\% reduction from the baseline.
This is primarily driven by its tendency to select the most conservative set of information sources, reflected in the largest reduction in tool calls of 63\% and, consequently, the greatest decrease in agent turns of 60\%.
Given that this setting provides the fewest information sources to traverse and synthesise, it also yields the lowest input and output token usage over the trajectory, with decreases of 72\% and 44\%, respectively.
As such, this setting is the most cost-efficient solution, reducing the median API cost per query from the \$1.15 USD baseline down to \$0.34 USD, representing a cost saving of 70\%.

In terms of final answer quality, this setting outperformed the baseline in 42.9\% of comparisons, and the setting with a Gemini 3.1 Pro router in 41.2\% of comparisons.
These findings suggest that the Claude Sonnet 4.6 routing layer can effectively pinpoint sources containing relevant information while maintaining a low false positive rate, though its conservatism may lead to false negative source selections, where it should have retrieved relevant information.
While, adopting a routing layer design is clearly beneficial for the performance of Code Chat, the choice of whether to use Gemini 3.1 Pro or Claude Sonnet 4.6 as the router backbone reflects a trade-off between absolute efficiency and final answer quality.

\summary{
Code Chat with a Gemini 3.1 Pro routing layer Pareto-dominates the baseline, reducing overall latency by 37\% and cost by 41\%, while also producing higher quality answers in 51.8\% of cases. 
In contrast, Sonnet 4.6 delivers the greatest efficiency, reducing latency by 55\% and cost by 70\%, while outperforming the baseline in 42.9\% of cases.
The choice of router backbone introduces a trade-off between efficiency and final answer quality.
}

\section{Implications}
\label{sec:lessons}
We now discuss the lessons learned from our experiments and the implications that can be derived from them.

\textbf{Implication 1: Answering Developer Queries in Large Scale Enterprise Environments Fundamentally Requires the Ability to Synthesise Knowledge from Heterogeneous Sources.}
The results in Figure~\ref{fig:codechat_sources} indicate that all five information sources are necessary to fully cover developers’ knowledge-seeking needs. 
Specifically, 45\% of developer queries require knowledge from more than one information source to answer. 
This highlights a clear divergence from open source research in automated Q\&A for developers, which often assumes isolated access to a single source such as code or documentation.
For example, answering code search queries requires AI agents to search across multiple code repositories and their version control systems to identify specific implementations and relevant historical context. 
Even when a query can be resolved solely from source code, the necessary information may still be distributed across repositories, requiring cross-repository knowledge synthesis—a setting that remains largely unexplored.
Similarly, supporting code understanding often requires agents to triangulate information across code repositories, internal documentation, communication channels, and work management platforms. 
At the same time, queries related to tooling and service knowledge further require integrating both internal and public developer documentation.
Therefore, to better align with developers' practical needs, future work should move beyond isolated settings and instead focus on systems and benchmarks that explicitly support search, reasoning, grounding, and synthesis over multiple information sources.

\textbf{Implication 2: The Sets of Information Sources Required to Answer Developer Queries Follow a Long-Tailed Distribution.}
As shown in Figure~\ref{fig:codechat_sources}, three sets of information sources account for 78\% of developer queries, while the remaining cases are distributed across a wide range of rarer combinations.

Among these, the most common set (41\%) is a singleton containing code repository only.
This largely coincides with our findings in RQ1, where \textit{code search} is the most frequent use case.
In these scenarios, searching for code implementations, as well as historical commits and pull requests, only requires information from the code repositories.
The second most common set (20\%) contains both code repository and internal documentation.
This largely corresponds to \textit{code understanding} use cases.
In these scenarios, the source code alone is insufficient for conveying the system’s overall purpose, the team’s conceptualisation of the high-level architecture, or the intended function of certain code implementations.
Such information is often captured in internal documentation.
The third most common set (17\%) contains both internal and public developer documentation.
This is often associated with queries regarding \textit{tooling and service knowledge}, where information on the company's tech stack, libraries, and platforms usually reside in the relevant developer documentation.

We find that internal communication channels and work management platforms, appear in more infrequent use cases.
For example, queries regarding project-level ownership can be answered by inferring from team communication channels and Scrum artefacts, while past incidents can be reconstructed from announcement channels and issue trackers.
Jira tickets may also provide information on reasons behind code implementation decisions, as well as software development practices.

This long-tailed distribution provides the opportunity for more efficient routing design.
For example, additional collection of usage data could enable the training of lightweight closed-set predictors~\cite{warner-etal-2025-smarter,jiao-etal-2020-tinybert} to route among the common query types, reserving the state-of-the-art backbone models for rare cases that require reasoning over the broader, open set of information sources.
Since our router-enhanced agents still require a median response time of 1.58 to 2.23 minutes, there remains substantial potential for data-driven efficiency gains by explicitly aligning agent designs with the observed distribution of developer query patterns.

\textbf{Implication 3: Unguided Search in Large Scale Ecosystems Leads to Suboptimal Agent Efficiency.}
As shown in Table~\ref{tab:final_result}, relying on unguided exploration of information sources through the agent’s implicit tool selection process increases latency by 37\%–55\%, which is primarily driven by a 38\%–63\% increase in the median number of tool calls.
The lack of a corresponding decrease in final answer quality suggests that approximately 9-15 tool calls are directed toward sources containing irrelevant information.
Such behaviour consistently induces an additional 12-18 unnecessary agent turns per query.
This pattern is consistent with a reactive agent design~\cite{DBLP:conf/iclr/YaoZYDSN023}, where tool use emerges incrementally without an explicit global plan over required information sources, making them inefficient in large, heterogeneous enterprise ecosystems where the search space is expansive and relevant information may be sparsely distributed. 
In contrast, using an explicit routing layer shifts the agent design towards a plan-and-solve style workflow~\cite{wang-etal-2023-plan}. 
By externalising source selection into an explicit pre-execution stage, the agent trajectory becomes targeted, avoiding open-ended exploratory branching during interaction.
Notably, efficiency gains can be achieved even when the routing layer uses the same backbone model as the agent itself, indicating that the improvement stems from architectural separation rather than differences in model capability.

\section{Threats to Validity}
\label{sec:threats}
We discuss the threats to both internal and external validity.

\textbf{Internal Validity.}
The lightweight coding and manual annotation process in RQ1 and RQ2.1 involve a degree of subjectivity.
To mitigate this threat in RQ1, two authors iteratively conducted open coding via multi-round discussion and refinement.
To mitigate this threat in RQ2.1, two authors independently engaged in manual annotation, achieving a substantial inter-rater agreement (Cohen’s $\kappa$ = 0.78) on 100 samples.
Any discrepancies were resolved with a third author.
To ensure a fair evaluation of final answers in RQ2.2, we anonymised the Code Chat configuration that generated each response.
To mitigate bias, we ensured that each query was independently evaluated by at least two software developers.
For each evaluator, we also randomised the order of queries and responses.
To mitigate fatigue, we separated sessions in to four 12-13 minute blocks, with 5-10 minute breaks after each block.
Additionally, each software developer was only allowed to evaluate at most one subset of questions per day.

\textbf{External Validity.}
Our study focuses exclusively on Atlassian's enterprise ecosystem, agent products, and software developers.
As such, our findings may not completely generalise to the use cases of software developers working with different agent products in other enterprise ecosystems.
Nevertheless, because we utilise state-of-the-art backbone models that are widely used, our results should capture behaviours, particularly those arising from model capabilities, that transfer across the broader class of agent-based software engineering tools.

\section{Conclusion}
\label{sec:conclusion}
In this industry experience report, we introduced Code Chat, a dedicated Q\&A agent designed to support developers working across large-scale enterprise ecosystems with heterogeneous information sources. 
From an empirical study of 300 developer queries, we identified three dominant needs, code search, code understanding, as well as tooling and service knowledge, which together account for the vast majority of usage patterns.
To improve efficiency in such expansive search spaces, we experiment with a dedicated routing layer design that explicitly infers the relevant information sources for each query upfront, thereby guiding the remainder of the agent’s workflow.
This significantly improves source-inference accuracy by up to 49\%, compared to the agent’s native implicit tool selection process.
Integrating this layer reduces overall latency of the system by up to 55\% and cost by up to 70\%, while also being able to improve final answer quality.
In summary, this report offers empirical findings from deploying enterprise-scale Q\&A agents in practice and presents a dedicated routing layer design, an effective mechanism for improving both overall agent efficiency and performance.
Looking ahead, we hope our study inspires future research to move beyond isolated settings and instead develop Q\&A systems and benchmarks that more closely reflect developer workflows in practice, explicitly supporting search, reasoning, grounding, and synthesis across diverse, heterogeneous information sources.

\section{Data Availability}
All prompts, source code, and datasets used in this study are proprietary to Atlassian and are not publicly released due to commercial confidentiality and internal security policies. 

\section{Disclaimer}
The perspectives and conclusions presented in this paper are
solely the authors’ and should not be interpreted as representing the official policies or endorsements of Atlassian or any
of its subsidiaries and affiliates. Additionally, the outcomes of
this paper are independent of, and should not be construed as
an assessment of, the quality of products offered by Atlassian.

\bibliographystyle{IEEEtran}
\bibliography{references}

\end{document}